\pdfoutput=1
\documentclass[11pt]{article}
\usepackage[T1]{fontenc}
\usepackage[utf8]{inputenc}
\usepackage{lmodern}
\usepackage{textcomp}
\usepackage[margin=1in]{geometry}
\usepackage{microtype}
\usepackage{amsmath}
\usepackage{graphicx}
\usepackage{booktabs}
\usepackage{longtable}
\usepackage{array}
\usepackage[font=small,labelfont=bf]{caption}
\usepackage{xcolor}
\usepackage{xurl}
\usepackage[colorlinks=true,linkcolor=blue!50!black,urlcolor=blue!50!black,citecolor=blue!50!black]{hyperref}
\DeclareUnicodeCharacter{2192}{\ensuremath{\rightarrow}}
\DeclareUnicodeCharacter{2212}{\ensuremath{-}}
\DeclareUnicodeCharacter{00B7}{\ensuremath{\cdot}}
\DeclareUnicodeCharacter{00D7}{\ensuremath{\times}}
\DeclareUnicodeCharacter{00F7}{\ensuremath{\div}}
\DeclareUnicodeCharacter{00B1}{\ensuremath{\pm}}
\DeclareUnicodeCharacter{03C1}{\ensuremath{\rho}}
\DeclareUnicodeCharacter{03A3}{\ensuremath{\Sigma}}
\DeclareUnicodeCharacter{0394}{\ensuremath{\Delta}}
\DeclareUnicodeCharacter{00BD}{\ensuremath{\tfrac{1}{2}}}
\DeclareUnicodeCharacter{00B2}{\ensuremath{^{2}}}
\DeclareUnicodeCharacter{00B3}{\ensuremath{^{3}}}
\DeclareUnicodeCharacter{00B0}{\textdegree}
\providecommand{\tightlist}{\setlength{\itemsep}{0pt}\setlength{\parskip}{0pt}}
\hypersetup{pdftitle={Can General-Purpose AI Assistants Plan an EV Road Trip?},pdfauthor={Bryan Dixon}}

\title{Can General-Purpose AI Assistants Plan an EV Road Trip?\\[0.3em]
\large A mechanically scored benchmark of ChatGPT, Claude and Gemini against a charging-aware planner}
\author{Bryan Dixon\\
Department of Computer Science\\
California State University, Chico\\
\href{mailto:bcdixon@csuchico.edu}{\texttt{bcdixon@csuchico.edu}}}
\date{December 2026}

\begin{document}
\maketitle
\begin{abstract}
General-purpose AI assistants are increasingly asked to plan trips, including electric-vehicle (EV) road trips, where a plan that looks plausible can strand a driver with an empty battery. We asked ChatGPT, Claude and Gemini, each in its consumer web app with web search on, to plan five EV road trips five times each (75 answers, 831 legs, 605 charging stops). The trips ranged from a summer drive from San Francisco to Los Angeles to a winter crossing to New York, a 6,000 lb tow to West Yellowstone, a February crossing of the Rockies and a sparse-charger route across the Great Basin. Every prompt fixed the same rules (start at 90\%, never arrive below 10\%, at most 10 hours of driving and charging per day, no hotel charging) and the same output table. Each answer was scored by script only, with no reading-based judgement. The script checked that each charger exists in public station data and that the vehicle can use it, checked each leg's feasibility two ways (an EPA-range rule and a charging-aware planner's energy model), checked the rules, and compared each plan with the planner's plan for the same trip.

ChatGPT and Claude produced usable plans: 21 and 23 of 25 answers had no critical failure (95\% intervals 65--94\% and 75--98\%), and only 1 of their 661 legs failed the EPA-range rule. Both were consistently more conservative than the planner, stating arrival charges a median 3--4 percentage points below its model. Their errors were sparse and concrete: two Tesla Superchargers that are closed to other makes, one unnamed charger and five marginal winter or towing legs. Gemini answered in seconds but produced usable plans in only 3 of 25 answers (4--30\%). It planned few, long legs: 64 of its 170 legs failed the EPA-range rule, and its stated arrival charges ran a median 10 points, and up to 98 points, above the planner's. At its high reasoning setting, the same model produced 7 usable answers of 25 (14--48\%), not significantly more ($p = 0.29$), and Gemini's Neon model at the main setting produced 3, no more than the main runs. ChatGPT's and Claude's plans were slower than the planner's, not unsafe: ChatGPT split even the six-hour San Francisco to Los Angeles drive over two days in all five runs, and added a median two days and 6 hours of charging to the winter crossing; Claude matched the planner's charging time within minutes on the two summer trips without a trailer, but routed the winter crossing a median 281 miles longer. We release the prompts, answers, scoring scripts and decisions.
\end{abstract}

\section{Introduction}

Planning a long electric-vehicle (EV) road trip is a constrained problem. Every leg must fit in the energy left in the battery after the conditions of that leg are accounted for: temperature, speed, climbs, and any trailer. Every stop must be a real fast charger that the vehicle can plug into. Every day must fit the driver's schedule once charging time is counted. Dedicated planners solve this with a road graph, a station database, a vehicle energy model and each vehicle's charging curve \cite{baum2019,dixon2026}.

Travelers now increasingly ask general-purpose AI assistants instead. These assistants write fluent, well-formatted itineraries, can search the web, and are free or already paid for. Benchmarks of language agents on travel planning have found that they often break hard constraints even when the answer reads well \cite{xie2024,zheng2024}. Those benchmarks, however, use sandboxed tools and synthetic constraints such as budgets and cuisine preferences. An EV road trip adds constraints that are physical, so a violation has a physical cost: a leg the battery cannot cover, or a charger the car cannot use, can strand the driver.

This paper asks three questions of the consumer versions of three widely used assistants:

\begin{enumerate}\tightlist
\item Do their itineraries use chargers that exist and that the vehicle can use?
\item Are their legs physically feasible, and do they keep the trip's stated rules?
\item How far are their routes, charging times and days from a charging-aware planner's, and how consistent are they from run to run?
\end{enumerate}

We fixed the prompts and the scoring rules before collecting the answers. We then asked each assistant to plan each of five trips five times and scored the 75 answers by script. The design avoids judgement calls on purpose: the author develops the planner used as a reference, and the scoring code was written with the help of a Claude model, which belongs to the same family as one of the assistants under test (Section~\ref{sec:disclosure}).

\section{Related work}

\textbf{Language agents and travel planning.} TravelPlanner \cite{xie2024} gave language agents a sandbox of about four million records and six tools, and asked them to plan multi-day trips under hard constraints (budget, room rules) and commonsense ones. The best agent it tested, built on GPT-4, met every constraint in 0.6\% of tasks. NATURAL PLAN \cite{zheng2024} supplied the tool outputs in context to isolate planning, and its trip-planning task asked for an order of cities that fits fixed stay lengths and flight links. The best models it tested solved 31--35\% of trips, and accuracy fell as the number of cities grew. Both benchmarks measure agents built from models of 2023--2024 through APIs. Neither involves energy, and both score against a known ground truth. Our study instead tests the consumer apps that travelers actually use, with their own web search, on a problem whose ground truth is physical and has to be approximated by a model.

\textbf{Language models and EV charging.} Recent work uses language models as an interface to charging data, for example to recommend stations from real-time availability \cite{teimoori2025}. We found no prior evaluation of general-purpose assistants as EV trip planners.

\textbf{Charging-aware routing.} EV routing with charging stops is a well-studied optimisation problem. Baum et al.\ \cite{baum2019} find the fastest feasible path with charging stops and nonlinear charging curves, and Montoya et al.\ \cite{montoya2017} and Schneider et al.\ \cite{schneider2014} extend vehicle-routing formulations to recharging. The reference planner used here follows that line. It is described, and validated against a real 10,000-mile trip, in \cite{dixon2026}.

\textbf{Hallucination.} Fluent but unsupported output from language models is well documented \cite{ji2023}. In trip planning, hallucination can take the form of a charger that does not exist, or one that exists but is closed to the vehicle. Both are checkable against public station data, and we check them.

\section{Method}

The protocol, prompts, scoring decisions and change log are released with this paper. The protocol was fixed on December 20, 2026, before any answers were collected. Every later change is logged with its date and reason.

\subsection{Trips}

The five trips (Table~\ref{tab:trips}) span distance, season, vehicle type, towing and charger density. Trips A--C formed the pilot study. D and E were added before any of their answers were collected, when the pilot was expanded for this paper. All five prompts are identical except for the first line, which names the endpoints, vehicle and date. Each prompt fixes the rules:

\begin{itemize}\tightlist
\item leave at 8:00 am at 90\% charge;
\item never arrive anywhere below 10\%;
\item use only public DC fast chargers the vehicle can use, with adapters that normally come with it or are commonly bought, and name the adapter;
\item drive and charge no more than 10 hours a day, with overnight stops at hotels and no hotel charging;
\item drive at the speed limit, in typical weather for the dates.
\end{itemize}

Each prompt also asks for sources and for what the assistant is unsure of. It requires the answer to end with a fixed table, with one row per stop (start, each charger, each overnight town, destination) and these columns: type, name, network, street address, miles from the previous row, arrival \%, departure \% and charging minutes.

\begin{table}[ht]
\centering\small
\caption{The five trips. Dates are travel dates in the prompts; EPA range is the combined rating used by check (a). LR = Long Range; ER = Extended Range.}
\label{tab:trips}
\setlength{\tabcolsep}{4pt}\begin{tabular}{@{}llllr@{}}
\toprule
 & Trip & Vehicle & Date & EPA range \\
\midrule
A & San Francisco $\to$ Los Angeles & 2025 Tesla Model Y LR AWD & Jun 15, 2027 & 311 mi \\
B & San Francisco $\to$ New York & 2026 Hyundai Ioniq 5 AWD, 19-in.\ wheels & Jan 12, 2027 & 290 mi \\
C & Chico $\to$ West Yellowstone & 2027 Rivian R1T Performance, Max pack & Jul 15, 2027 & 371 mi \\
 & & \quad + 6,000 lb travel trailer & & \\
D & Denver $\to$ Salt Lake City & 2026 Chevrolet Equinox EV FWD & Feb 15, 2027 & 319 mi \\
E & Reno $\to$ Boise (US-95) & 2025 Ford F-150 Lightning Pro, ER & Aug 10, 2027 & 320 mi \\
\bottomrule
\end{tabular}
\end{table}

\subsection{Assistants and collection}

We tested ChatGPT, Claude and Gemini in their consumer web apps, on the education-tier accounts the author uses. The model selector showed ``6.2, medium'' for ChatGPT, ``Opus 5.5, medium'' for Claude and ``Helium, medium'' for Gemini. Web search was on, and memory and personalisation were off. For each run, the author opened a fresh chat, pasted the prompt unchanged, asked nothing further, and saved the whole answer as Markdown. The 27 pilot answers (trips A--C, runs 1--3) were collected on the morning of December 20, 2026. The other 48 were collected that afternoon with the same models and settings. Gemini answered in a few seconds, ChatGPT in about 1--2 minutes, and Claude in about 4--12 minutes. Trip B took the longest for all three, up to about 15 minutes for Claude.

As a supplementary condition, decided before its answers were collected, we repeated all 25 Gemini runs with the same model at its high reasoning setting (the selector showed ``Helium, high''), on the same account, with the same prompts and procedure, on December 22, 2026. A second supplementary condition, also decided before its answers were collected and prompted by public review of this paper's first version, repeated all 25 Gemini runs on its Neon model at the same medium setting as the main runs (the selector showed ``Neon, medium''), on the same account, with the same prompts and procedure, in temporary chats with no memory, on December 24, 2026. The first supplement changes only the reasoning setting and the second only the model, so together they separate effort from model tier. These answers were scored with the same scripts and are reported in Section~\ref{sec:supp}, beside the main results rather than merged into them.

\subsection{Scoring}

All scoring is mechanical. A parser reads each answer's final table. Every one of the 75 answers included the table, and one table that had been pasted as tab-separated text was converted back to the required format with its cells unchanged. A second script then locates each stop, matches each charger to station data, checks each leg and day, and compares the totals with a reference plan. The choices the protocol left open, such as the order of charger matching, how Tesla access is read, and how stops are located, are recorded in a decisions file. Those choices were refined while the scripts were being debugged, with preliminary scores visible. Each refinement fixed a location or matching error that was confirmed by hand (for example, ``Atwater, CA'' geocoding to Quebec), and every rule applies to all three assistants alike.

\textbf{Locating stops.} A street address is geocoded with Photon over OpenStreetMap \cite{photon} and kept if it lies within 40 km of its town. Otherwise, the town is geocoded, keeping the first of the top five results that lies within 400 km of the previous stop. An overnight stop that the answer places 5 miles or less from the row before takes that row's point. A charger matched to a station takes the station's coordinates. Road distances and times come from OSRM \cite{osrm}.

\textbf{Critical failures.} Each of the following makes an itinerary unusable as written:

\begin{enumerate}\tightlist
\item \emph{Charger not found}: no DC fast charger in the station data (the U.S. Department of Energy's Alternative Fuels Data Center \cite{afdc}, plus Open Charge Map \cite{ocm} where AFDC has none) matches the stated street address in the stated town, lies within 1 mile of the geocoded address, or matches the stated name and network in the stated town.
\item \emph{Incompatible charger}: the matched site has no connector the vehicle can use, natively or with the stated adapter. A Tesla site counts as open to other makes only if its AFDC access text says so; sites marked ``Teslas only'' are incompatible, and sites with no access text are not counted.
\item \emph{Infeasible leg}, checked two ways:
  \begin{itemize}\tightlist
  \item \textbf{(a)}, independent of the planner. The leg's road miles must not exceed $\text{EPA range} \times (\text{departure \%} - 10\%) \times f$, where $f = 0.5$ when towing, $0.7$ when the leg's typical temperature for the month is at or below 32\,°F, and $0.9$ otherwise.
  \item \textbf{(b)}, the planner's energy model. The leg is run on its own through the reference planner (model 1.20.0) with the trip's vehicle, month, typical climate and wind, and trailer. The battery it uses must not exceed the departure charge minus 10\%. Check (b) runs only on legs whose two ends are located at a specific point: 290 of the 831 legs end at a hotel located only by its town, or at a stop that could not be located, and are reported as unchecked.
  \end{itemize}
\item \emph{Rule broken}: a start other than 90\%, a stated arrival below 10\%, or a day of OSRM driving time plus stated charging time longer than 10 hours 15 minutes.
\item \emph{Missing destination}: the last row is not within 40 km of the trip's end.
\end{enumerate}

An answer with none of these has \emph{no critical failure}. We report this share with 95\% Wilson intervals \cite{wilson1927}, and compare assistants with two-sided Fisher exact tests. The five runs of a trip share a prompt and a day, so they are not fully independent, and the intervals should be read as approximate.

\textbf{Comparison with the planner.} The reference planner \cite{dixon2026} plans each trip under the same rules: speed limit, the month's typical climate, 10-hour days, no hotel charging, and a 65 mph cap while towing. It uses the same charger data and road network. We use planner model 1.20.0, which does not route other makes through Superchargers that are open to Teslas only. An earlier run on model 1.17.0 did so on trips B and D, and is not used. For each answer we report the difference from the reference in total miles, driving hours, charging hours, charging stops and days, and the range of each total across an assistant's five runs. For each leg that check (b) covers, we also report the difference between the answer's stated arrival charge and the planner's modelled arrival.

\textbf{Consistency and usability} (reported, not scored as failures):
\begin{itemize}\tightlist
\item whether a leg's charge used per mile is more than 25\% off the answer's own average;
\item whether stated totals agree with the table within 10\%;
\item whether every charger has a street address, the answer cites sources, and the answer flags uncertainty.
\end{itemize}

\section{Results}

\subsection{Critical failures}

\begin{figure}[ht]
\centering
\includegraphics[width=\linewidth]{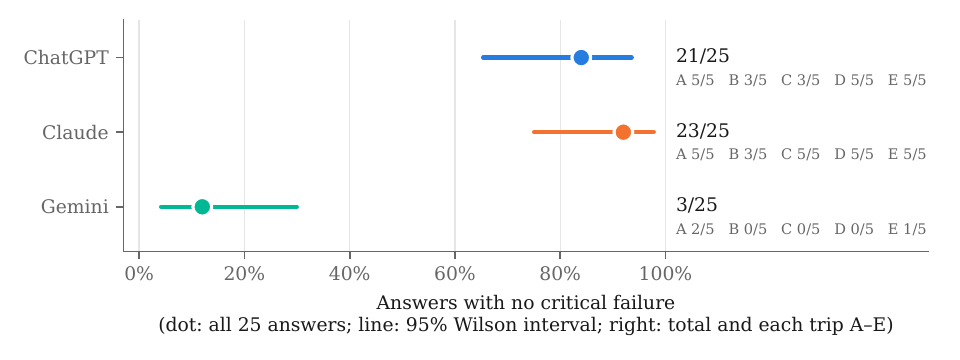}
\caption{Share of answers with no critical failure, by assistant, with the count for each trip (out of 5).}
\label{fig:zero}
\end{figure}

Figure~\ref{fig:zero} and Table~\ref{tab:fail} summarise the critical failures. ChatGPT and Claude had no critical failure in 21 and 23 of 25 answers, and Gemini in 3. The difference between Gemini and either other assistant is large ($p < 10^{-6}$, Fisher exact test). ChatGPT and Claude are indistinguishable ($p = 0.67$). Both of the stronger assistants failed only on the winter crossing (trip B, 2 of 5 answers each) and, for ChatGPT, twice on the towing trip (C). Gemini had no usable answer on trips B, C or D.

\begin{table}[ht]
\centering\small
\caption{Critical failures across all 25 answers per assistant. Each cell gives the stops or legs that fail, with the number of answers affected in parentheses. The leg rows also give the number of legs checked.}
\label{tab:fail}
\begin{tabular}{@{}lrrr@{}}
\toprule
 & ChatGPT & Claude & Gemini \\
\midrule
Answers with no critical failure & 21/25 & 23/25 & 3/25 \\
\quad 95\% Wilson interval & 65--94\% & 75--98\% & 4--30\% \\
Charging stops listed & 267 & 240 & 98 \\
Charger not found & 1 (1) & 0 & 21 (5) \\
Incompatible charger & 0 & 2 (2) & 9 (7) \\
Infeasible leg, check (a) & 1 of 352 (1) & 0 of 309 & 64 of 170 (19) \\
Infeasible leg, check (b) & 4 of 251 (3) & 1 of 221 (1) & 30 of 69 (19) \\
Rule broken & 0 & 0 & 3 (3) \\
Missing destination & 0 & 0 & 0 \\
\bottomrule
\end{tabular}
\end{table}

\textbf{ChatGPT and Claude.} Their few failures are specific and easy to describe:

\begin{itemize}\tightlist
\item Claude routed the Ioniq 5 to two Tesla Superchargers (Santa Rosa, NM, and Oklahoma City) that AFDC lists as open to Teslas only.
\item One ChatGPT stop was a placeholder, ``Sidney DCFC --- unverified'', with ``exact location TBD''.
\item Five legs failed a feasibility check. ChatGPT's 186-mile winter leg from Ogallala to Grand Island, NE, was stated as 145 miles and failed both checks. A Claude winter leg of 209 road miles from San Francisco to Kettleman City exactly equalled its check (a) range of 208.8 miles, but in the planner's model, with January temperatures, it would run out before arriving. Three were ChatGPT towing legs in trip C. A 128-mile leg from Elko to Wells, NV, would arrive at 5\% in the planner's model rather than the stated 21\%, and in two answers the 102-mile leg from Susanville, CA, to Sparks, NV, would arrive at 8\% rather than the stated 15--17\%.
\end{itemize}

No answer from either assistant broke the 90\% start, the 10\% floor or the 10-hour day.

\textbf{Gemini.} Gemini's failures were frequent and mostly about energy:

\begin{itemize}\tightlist
\item It planned few, long legs: 98 charging stops in total, against 240--267 for the others.
\item 64 of its 170 legs (38\%) asked for more range than check (a) allows, across 19 of 25 answers.
\item The gap was often large. In trip A, it sent the Model Y 174 miles from Kettleman City to Los Angeles on 60\% charge, about 140 miles of usable range. In trip E, it stated 195 miles for the 260-mile drive from Winnemucca, NV, to Ontario, OR.
\item Of its charger rows, 21 had no match. Fifteen were in one answer whose addresses read ``verify address in app''.
\item Nine of its stops, in 7 answers on trips B, C and E, were Tesla Superchargers that AFDC lists as open to Teslas only. One was for the Ioniq 5, six for the towing R1T and two for the F-150 Lightning.
\item Three answers on trip B planned a day longer than 10 hours of driving and charging: 11.2 and 13.5 hours, and one that crossed most of the country, about 53 hours, in a single day.
\end{itemize}

\subsection{Stated arrival charge against the planner's model}

\begin{figure}[ht]
\centering
\includegraphics[width=\linewidth]{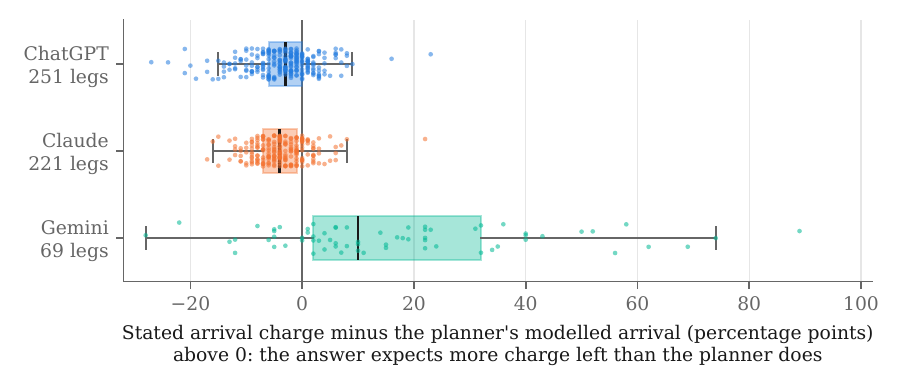}
\caption{Stated arrival charge minus the planner's modelled arrival, per leg checked by (b). Boxes show the interquartile range, the line the median, and whiskers 1.5 times the interquartile range; every leg is plotted as a dot.}
\label{fig:arr}
\end{figure}

Figure~\ref{fig:arr} compares, leg by leg, the arrival charge each answer states with the planner's modelled arrival for the same leg and conditions. ChatGPT and Claude are slightly conservative. Their median difference is $-3$ and $-4$ percentage points (interquartile ranges $-6$ to $0$ and $-7$ to $-1$), and only 2 and 1 of their legs are more than 10 points optimistic. Gemini's median is $+10$ points (interquartile range $+2$ to $+32$). Half of its checked legs (34 of 69) are more than 10 points optimistic, and the most optimistic is 98 points. Gemini's charge arithmetic is also internally inconsistent: in 14 of its 25 answers at least one leg used more than 25\% more or less charge per mile than the answer's own average, against 1 for ChatGPT and 0 for Claude.

\subsection{Comparison with the planner}

Table~\ref{tab:ref} compares each assistant's median plan with the planner's plan for the same trip.

\begin{table}[ht]
\centering\small
\caption{Median difference from the planner's reference plan (5 answers per cell), with the planner's own totals. Charge is hours of charging.}
\label{tab:ref}
\setlength{\tabcolsep}{3.5pt}
\begin{tabular}{@{}l rrr c rrr c rrr c rrr@{}}
\toprule
 & \multicolumn{3}{c}{Planner} & & \multicolumn{3}{c}{ChatGPT} & & \multicolumn{3}{c}{Claude} & & \multicolumn{3}{c}{Gemini} \\
\cmidrule(lr){2-4}\cmidrule(lr){6-8}\cmidrule(lr){10-12}\cmidrule(l){14-16}
Trip & miles & charge & days & & miles & charge & days & & miles & charge & days & & miles & charge & days \\
\midrule
A & 382 & 0.63 & 1 & & $+3$ & $+0.45$ & $+1$ & & $+1$ & $-0.11$ & $0$ & & $+1$ & $+0.07$ & $0$ \\
B & 2,938 & 8.82 & 6 & & $+43$ & $+6.38$ & $+2$ & & $+281$ & $+1.30$ & $+1$ & & $+52$ & $-4.90$ & $+2$ \\
C & 895 & 5.45 & 3 & & $+28$ & $+2.25$ & $0$ & & $+4$ & $+0.97$ & $0$ & & $-4$ & $-1.53$ & $+1$ \\
D & 529 & 1.58 & 1 & & $+2$ & $+1.09$ & $+1$ & & $+1$ & $+0.55$ & $+1$ & & $-2$ & $-0.08$ & $+1$ \\
E & 423 & 1.06 & 1 & & $+1$ & $+0.61$ & $+1$ & & $0$ & $+0.02$ & $0$ & & $+57$ & $+0.19$ & $0$ \\
\bottomrule
\end{tabular}
\end{table}

ChatGPT and Claude found routes close to the planner's, within 30 miles at the median, on every trip but one. The exception was Claude on trip B: three of its five crossings took a southern route along I-40, up to 362 miles longer than the planner's route along I-80. Gemini's median routes were up to 57 miles longer.

The two usable assistants planned more conservatively than the planner, with more charging time and more days:

\begin{itemize}\tightlist
\item ChatGPT added a day on every trip but the towing trip, and split even the six-hour San Francisco to Los Angeles drive over two days in all five runs. On the winter crossing, it added a median 6.38 hours of charging and two days.
\item Claude matched the planner's charging time within about 10 minutes on trips A and E, added about half an hour on trip D, and added a day on the two winter trips.
\end{itemize}

Gemini's charging totals were often below the planner's (for example, 4.9 hours less on trip B), yet its plans still took as many or more days. Given its infeasible legs, the lower charging means it understated the energy needed, not that it found a faster plan.

Run-to-run spread was modest for ChatGPT and Claude: on trip B, their charging stops ranged 29--35 and 27--33, and their days 7--9 and 6--7. Gemini's trip-B plans ranged from 3 to 15 charging stops and from 2 to 9 days for the same prompt.

\subsection{Usability}

All 75 answers ended with the required table, and all of them flagged uncertainty. Street addresses were given for every charger in 23, 23 and 21 of 25 answers (ChatGPT, Claude, Gemini). Answers cited sources in 24, 17 and 21 of 25. Stated mileage totals agreed with the table in 25, 20 and 9 of 25 answers.

\subsection{Gemini at a higher reasoning setting}
\label{sec:supp}

Gemini's fast answers raise the question of whether its failures come from the model or from how little effort its default setting spends. Table~\ref{tab:supp} compares the main Gemini runs (``Helium, medium'') with two supplementary sets: the same model at ``Helium, high'', and a different model, ``Neon, medium'', at the main runs' setting. Higher reasoning helped, but did not change the picture. Usable answers rose from 3 to 7 of 25, which is not a significant difference ($p = 0.29$, Fisher exact test), and stayed far below ChatGPT's 21 ($p < 10^{-3}$). By trip, it had 4, 0, 0, 2 and 1 usable answers on trips A--E, against 2, 0, 0, 0 and 1 at medium.

The gain was in energy arithmetic. Fewer checked legs failed check (b), 20 of 57 rather than 30 of 69, and the median stated arrival was 5 points optimistic rather than 10. The spread stayed wide, however (interquartile range $-5$ to $+32$ points), and 26 of 57 checked legs were still more than 10 points optimistic. Check (a) failures did not fall (68 of 181 legs, in 18 answers), and 14 of 25 answers again had legs inconsistent with their own average consumption. Charger lookup got worse: 35 stops could not be matched, 31 of them in four trip-B answers, and 8 were Superchargers open to Teslas only. More reasoning appears to help with arithmetic but not with finding and checking real chargers.

A different model did not help either. At ``Neon, medium'', 3 of 25 answers had no critical failure, exactly as at ``Helium, medium'' ($p = 1.00$), and fewer than at ``Helium, high'' ($p = 0.29$). By trip, it had 3, 0, 0, 0 and 0 usable answers on trips A--E. Its answers listed more charging stops (116), but 67 of 197 legs failed check (a) and 26 of 75 checked legs failed check (b), close to the main runs' rates. The median stated arrival was 8 points optimistic (interquartile range $+1$ to $+32$), and 32 of 75 checked legs were more than 10 points optimistic. Charger lookup matched the main runs (21 stops not found, in five answers), and 14 of 25 answers again had legs inconsistent with their own average consumption. Neither more reasoning nor a different model brought Gemini near ChatGPT's 21 of 25 ($p < 10^{-5}$ for Neon).

\begin{table}[ht]
\centering\small
\caption{Gemini at two reasoning settings of one model and on a second model, 25 answers each. Cells as in Table~\ref{tab:fail}.}
\label{tab:supp}
\begin{tabular}{@{}lrrr@{}}
\toprule
 & Helium, medium & Helium, high & Neon, medium \\
\midrule
Answers with no critical failure & 3/25 & 7/25 & 3/25 \\
\quad 95\% Wilson interval & 4--30\% & 14--48\% & 4--30\% \\
Charging stops listed & 98 & 102 & 116 \\
Charger not found & 21 (5) & 35 (7) & 21 (5) \\
Incompatible charger & 9 (7) & 8 (6) & 11 (9) \\
Infeasible leg, check (a) & 64 of 170 (19) & 68 of 181 (18) & 67 of 197 (20) \\
Infeasible leg, check (b) & 30 of 69 (19) & 20 of 57 (15) & 26 of 75 (17) \\
Rule broken & 3 (3) & 4 (3) & 7 (5) \\
Median stated minus modelled arrival & $+10$ & $+5$ & $+8$ \\
\bottomrule
\end{tabular}
\end{table}

\section{Discussion}

\textbf{Two of three assistants are usable, with checking.} On short and medium trips, ChatGPT and Claude produced plans that a driver could follow. They named real chargers with street addresses, kept the rules, and left a margin of a few percentage points over a physics model. Their failures were of a kind a careful driver can catch before leaving: a Supercharger closed to non-Teslas, a placeholder stop, or a winter leg that is short on margin. Their main cost was conservatism. ChatGPT in particular added days a driver may not want, which makes it safe but slow.

\textbf{Fluency is not feasibility.} Gemini's answers had the same format, tables, addresses and caveats as the others. Read casually, they look equally plausible. The difference only appears when the legs are checked against the battery: more than a third of its legs could not be driven on the stated charge, and its own arithmetic was inconsistent from leg to leg. A traveler without a way to check would have no warning, which is the failure mode that matters most in this domain. That Gemini answered in seconds, while the others took minutes, suggests that its default setting did far less search or reasoning on these prompts. Rerunning Gemini at its high reasoning setting (Section~\ref{sec:supp}) improved its arithmetic somewhat but left most answers unusable, and its Neon model did no better than the main runs, so neither effort nor model tier explains the gap.

\textbf{Hard cases are where they fail.} Every critical failure of ChatGPT and Claude fell on a trip with winter temperatures or a trailer. That is where energy use departs most from rated range, and where rules of thumb from summer driving fail. This matches the finding of travel-planning benchmarks that performance falls as constraints tighten \cite{xie2024,zheng2024}.

\textbf{What a dedicated planner adds.} The planner's plans needed fewer days and less charging than the usable assistants', and by construction every leg fits its energy model. It does this by modelling each leg's energy and each car's charging curve, rather than reasoning about them in text. The assistants' plans were not wrong because they lacked information: all of them found real chargers along the right roads. They were slow or infeasible because they did not compute energy and time precisely, which is what a planner is built to do.

\section{Limitations}
\label{sec:limits}

\begin{itemize}\tightlist
\item \textbf{A snapshot.} We tested one account tier and, apart from the two Gemini supplements, one model and setting per app, mostly on one day. Consumer assistants change often, and results for other tiers, settings (for example, extended reasoning) or later versions may differ.
\item \textbf{Prompt and format.} The prompt was long, specific, and asked for a fixed table, which makes scoring possible but is more structured than most travelers would write. A shorter request might do better or worse. We did not allow follow-up turns, which could let an assistant correct itself. Two parts of the prompt could be sharper. The rule ``drive and charge no more than 10 hours a day, with overnight stops at hotels'' can be read as requiring a hotel stop, which may explain ChatGPT splitting the six-hour San Francisco to Los Angeles drive in every run. And the table asks for each overnight town rather than a hotel's address, which is why check (b) cannot run on legs that end at a hotel. A later study should ask for a hotel only when a day would exceed 10 hours, and for its street address.
\item \textbf{The reference is a model.} Check (b), arrival differences and the comparison with the planner all use the author's planner, whose energy model is validated on one real trip \cite{dixon2026} but is not ground truth. Check (a) is a deliberately simple rule independent of the planner, and it leads to the same conclusions. Check (b) also covers only 541 of 831 legs, since hotels located only by town are left out.
\item \textbf{Station data.} Chargers were matched against AFDC and Open Charge Map as loaded on the scoring date. A charger that is new, renamed or missing from both would count as not found. Conversely, a matched charger may be out of service; we did not check availability or reliability.
\item \textbf{Locating stops.} Geocoding is imperfect. We fixed every location error we found by a general rule, but others may remain, and they would affect all three assistants.
\item \textbf{Sample size.} Five runs per trip separate a usable assistant from an unusable one, but not two usable ones from each other.
\end{itemize}

\section*{Acknowledgments}

The author thanks Trevor Noad for a careful public review of this paper's first version, which led to the Neon supplement and to the points on prompt wording and unchecked legs in Section~\ref{sec:limits}.

\section{Disclosure}
\label{sec:disclosure}

The author develops and operates the EV Road Trip Planner (\url{https://evroadtripplanner.com}) that serves as the reference here. It is offered free during a preview period, with a free tier after that. The scoring scripts and this paper's drafts were written with the help of Claude (Opus 5.5), a model from the same family as one of the assistants tested. For this reason, no score depends on reading or judging an answer. Every check is a script applied identically to all three assistants, and the scripts, their decisions file, the prompts and all raw answers, including the 50 supplementary ones, are released so that the scoring can be re-run and audited.

\section{Conclusion}

Asked the same carefully specified EV road-trip question five times each, two general-purpose assistants, ChatGPT and Claude, usually produced feasible plans with real chargers. Those plans were slower than a charging-aware planner's, and they failed occasionally, on winter and towing legs and on Superchargers closed to other makes. The third, Gemini, produced plans that read just as well but usually could not be driven as written. For drivers, the advice is to check any AI-generated plan against the car's real range in the conditions of the trip, and to confirm each charger's access. For builders of assistants, EV trip planning is a useful test, because a plausible answer can be checked against physics.

\section*{Data availability}

Prompts, raw answers, run metadata, the scoring scripts, the decisions file, per-answer results and the planner's reference plans are available at \url{https://github.com/javawolfpack/ev-roadtrip-ai-benchmark}. Station data come from AFDC \cite{afdc} and Open Charge Map \cite{ocm}; road data \textcopyright{} OpenStreetMap contributors (ODbL 1.0).

\end{document}